# Enhanced Electric-Field Effect on Half-metallicity in Antiferromagnet $CrPS_4$

Sihui Wu[1,2], Chunlan Ma[3,4,*], Yipeng An[5], Zhigao Hu[1], and Shi-Jing Gong[1,2,*]

[1]Engineering Research Center of Nanophotonics & Advanced Instrument (Ministry of Education), Department of Physics, School of Physics, East China Normal University, Shanghai, 200241, China
[2]Collaborative Innovation Center of Extreme Optics, Shanxi University, Taiyuan, Shanxi, 030006, China
[3]Key Laboratory of Intelligent Optoelectronic Devices and Chips of Jiangsu Higher Education Institutions, School of Physical Science and Technology, Suzhou University of Science and Technology, Suzhou, 215009, China
[4]Advanced Technology Research Institute of Taihu Photon Center, School of Physical Science and Technology, Suzhou University of Science and Technology, Suzhou, 215009, China
[5]School of Materials Science and Engineering & School of Physics, Henan Normal University, Xinxiang 453007, China

**Half-metallicty (HM) in two-dimensional (2D) A-type antiferromagnet (AFM) bilayers can be obtained by perpendicular electric fields via spin-dependent band alignment, which activates the great potential of AFM. However, recent experiments on bilayer A-type antiferromagnet $CrPS_4$ revealed that, the electric-field-induced energy level shift may not suffice to create a semiconductor (SM)-to-HM transition (Nat. Nanotechnol. 609, 20 (2025); Nat. Nanotechnol. 590, 20 (2025)). Theoretical analysis based on the relation $U=Ed$ indicates that, to generate a sufficient electrostatic potential difference between layers for SM-HM transition, a larger interlayer spacing can lower the required electric field. Using first-principles calculations, we comparatively investigate electric-field effect in bilayer and tetralayer $CrPS_4$, and find that the tetralayer $CrPS_4$ achieves HM with a much lower electric field than the bilayer, solving the most critical bottleneck in experiments. Layer-projected band analysis shows that SM-HM transition, *i.e.*, gap closure, originates from the two outermost layers, with the two inner layers acting as the intercalation to increase the spacing between the outmost layers. The insertion of h-BN monolayer into bilayer $CrPS_4$ can likewise achieve the same effect. Our work offers clear theoretical guidance for future experiments and promotes the use of antiferromagnets in spintronics.**

Two-dimensional (2D) magnetic materials, initially represented by $Cr_2GeTe_6$ [1] and $CrI_3$ [2], provide an excellent platform for electrically controlled magnetism, such as voltage-tunable magnetocrystalline anisotropy [3, 4] and electric-field-controlled antiferromagnet-ferromagnet (AFM-FM) phase transition [5, 6], etc. Among the various 2D magnetic materials experimentally reported to date, AFMs account for a large proportion [6–13]. For traditional three-dimensional (3D) AFMs, the zero macroscopic magnetic moment limits their wide application, which has led to a common perception: AFMs are useless. However, the flexible and tunable magnetism of 2D AFMs has changed this perception. According to numerous theoretical and experimental reports, 2D A-type antiferromagnets have made progress in various areas, including magnetic tunnel junctions [14–16], spin field-effect transistors [17–20], and magnonic devices [21–23]. Two-dimensional A-type AFMs consist of ferromagnetically ordered layers with antiparallel magnetizations in neighboring layers, which means that, in an even-layer structure, the opposing moments compensate, yielding zero net magnetization. Our previous theoretical investigations have proven that in an A-type AFM bilayer, a perpendicular electric field can produce a metallic spin-polarized channel, *i.e.*, half-metallicty (HM) [17, 24]. HM and AFM can coexist because the total magnetic moment depends on all occupied states, while electrical conduction is governed by states near the Fermi level.

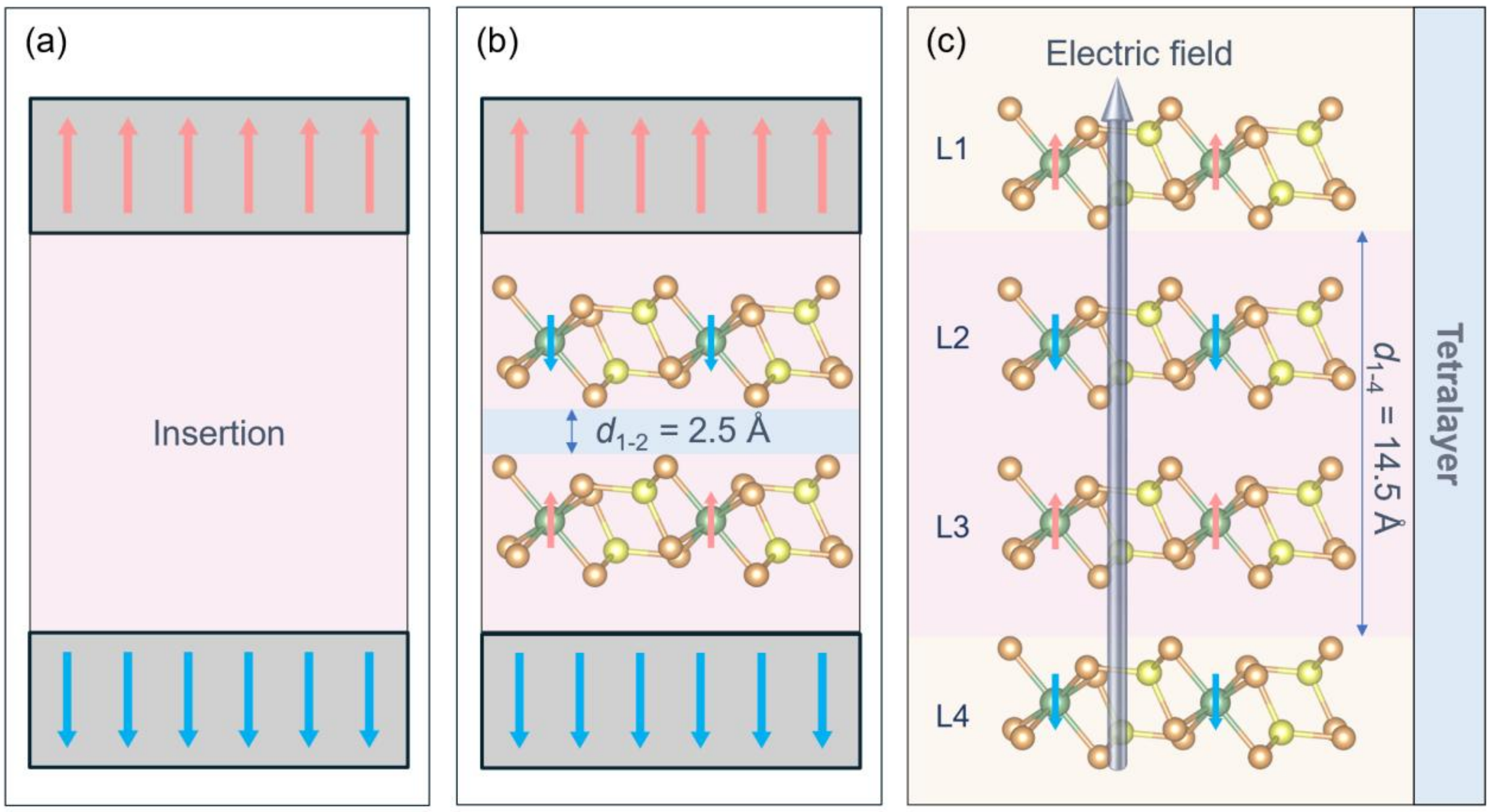

**Fig. 1 The scheme of enhancing the interlayer space of the A-type AFM bilayer.** (a) Increasing the interlayer spacing of AFM bilayer through insertion, where the red and blue arrows in the upper and lower gray regions representing opposite magnetic moments, indicating an AFM bilayer. (b) Taking bilayer $CrPS_4$ as an example, additional two layers of $CrPS_4$ can serve as the insertion, which enhances the interlayer space between the top and bottom layers, as well as ensures complete compensation of the magnetic moments. Alternatively, a single layer of h-BN can also be chosen as the insertion (Fig.S3 in SI). (c) Bilayer $CrPS_4$ plus the two inserted layers forms a tetralayer $CrPS_4$, with layers labeled L1–L4 from top to bottom, and the separation between the outermost layers L1 and L4 noted as $d_{1-4}$ = 14.5 Å. Red and blue arrows on the Cr atoms indicate antiparallel magnetizations in neighboring layers. Gray arrows define the positive electric-field direction, pointing from the bottom toward the top layer.

$CrPS_4$ is an air-stable A-type antiferromagnetic semiconductor with a Néel temperature of approximately 38 K [25–29]. Optical measurements and electronic-structure studies established its semiconducting nature, with a band gap of approximately 0.79 eV [25–27, 30, 31]. In particular, in the bilayer $CrPS_4$ transistor recently proposed in experiment [20], Yao *et al.* found that the spin degeneracy of the bilayer A-type AFM can indeed be split by an external electric field via Stark effect, which agrees well with our theoretical prediction [17]. However, this electric field-induced splitting is found to be insufficient to bring the valence band maximum (VBM) and conduction band minimum (CBM) together to meet at the Fermi level; consequently, the Fermi level was electrostatically parked near the CBM so that only one spin channel is populated—producing a spin-polarized (half-metallic-like) transport regime without actually closing the gap [24].

The key challenge is therefore to enhance the effect of the electric field—that is, to close the gap with a smaller electric field. Theoretical analysis based on the relation U=Ed indicates that, to generate a given electrostatic potential difference between 2D AFM layers, a larger interlayer spacing can lower the required electric field. Physically, introducing intercalation is one of the primary ways to increase the interlayer spacing [32–34]. For example, inserting tetrabutylammonium ions into CrSBr increased the layer spacing from 7.8 to about 13.4 Å, which, however, switches the magnetic order from antiferromagnetic to ferromagnetic order [33]. In $FePS_3$, inserting 1-ethyl-3-methylimidazolium ions increases the c-axis lattice parameter from 6.72 to 10.40 Å, and lowers the Neél temperature from 120 K to 78 K [34].

Regarding the issue of electric-field control of the HM in A-type AFM, the simplest approach of intercalation is to increase the layer thickness. Taking tetralayer $CrPS_4$ as an example, the inner two layers can serve as the insertion layers, which increase the separation between the two outermost layers. We name this kind of insertion as “homogeneous intercalation”. The important advantages of this homogeneous intercalation approach are: (1) it reduces the experimental difficulty in material preparation, since no foreign material is required as an insertion layer; and (2) the A-type alternating magnetic order is well preserved and free from interference from foreign materials. Here, using first-principles calculations, we reveal that the calculated critical field for gap closure is 0.68 V/Å in the bilayer $CrPS_4$, which is more than two times larger than that of the tetralayer 0.26 V/Å. If a 2D h-BN layer is inserted into the bilayer $CrPS_4$, we find that the critical electric field can also be decreased to 0.30 V/Å (Fig.S3 in SI). Although the insertion substantially decreases the critical electric field, these electric field values are still very large from an experimental point of view. However, we should note that the uniform electric field used in theoretical calculations cannot be directly compared numerically with the gate-tuned electric field in experimental devices, as there are fundamental differences in their application modes and spatial field distribution. In our simulations, a uniform electric field is applied throughout the entire freestanding system. By contrast, in experiments, the electric field is applied via gate voltage, and is strongly affected by substrates, dielectric environments, screening, interfacial charges.

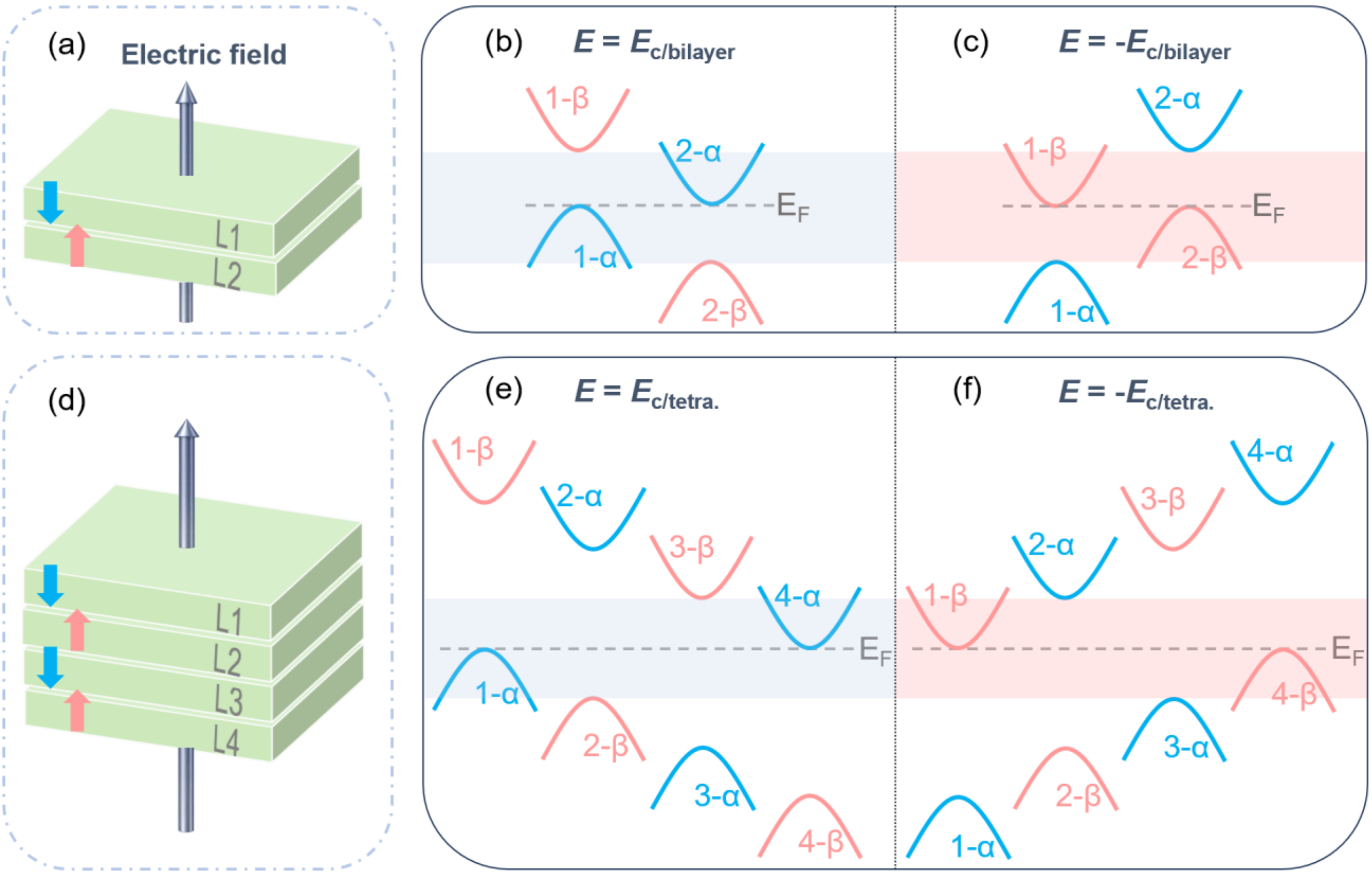

**Fig. 2. Layer-dependence of electric-field-induced spin-selective gap closure.** (a) Bilayer and (d) tetralayer A-type AFM, in which layers are numbered from top to bottom, and the upward arrows define the positive electric-field direction. (b and c) Bilayer band alignments at $E = E_{c/bilayer}$ and $-E_{c/bilayer}$, respectively. (e and f) Tetralayer band alignments at $E = E_{c/tetra.}$ and $-E_{c/tetra.}$, respectively. Here, $E_{c/bilayer}$ and $E_{c/tetra.}$ are the critical fields for spin-selective gap closure. Blue and red curves denote spin-α and spin-β, respectively. Positive and negative critical fields close the spin-α and spin-β gaps, respectively.

Geometry optimization and electronic-structure calculations are performed within density functional theory (DFT) using the projector augmented-wave (PAW) method [35] as implemented in the Vienna Ab initio Simulation Package (VASP) [36]. The Perdew-Burke-Ernzerhof generalized gradient approximation (GGA-PBE) is used for the exchange-correlation functional [37]. The plane-wave energy cutoff is 600 eV, and the total-energy convergence criterion is $10^{-6}$ eV. A vacuum region greater than 20 Å is included to separate periodic slab images. All atoms are relaxed until the Hellmann-Feynman force on each atom is below 0.01 eV/Å. Van der Waals interactions are treated with the DFT-D3 method [38], and the Brillouin zone is sampled using a Γ-centered $5 \times 7 \times 1$ Monkhorst-Pack grid. All calculations neglect spin-orbit coupling. The electric field is applied perpendicular to the $CrPS_4$ layers, with its positive direction defined from the bottom toward the top layer.

The bilayer and tetralayer $CrPS_4$ with the A-type AFM order can be seen in Fig.1, in which each layer is ferromagnetically ordered, and neighboring layers have antiparallel magnetizations. The inserted bilayer $CrPS_4$ enhances the interlayer space between the top and bottom layers, as well as ensures complete compensation of the magnetic moments. The bilayer interlayer spacing, $d_{1\text{-}2}$ = 2.5 Å, agrees well with the previous reports [39]. The tetralayer spacing, $d_{1\text{-}4}$ = 14.5 Å denotes the separation between the outermost layers L1 and L4. $CrPS_4$ has a monoclinic structure with space group $C_2$, in which Cr and P atoms occupy distorted octahedral and tetrahedral coordination environments. The optimized in-plane lattice parameters are $a$ = 10.81 Å and $b$ = 7.17 Å, consistent with reported values [25, 26]. Layers are labeled from top to bottom, *i.e.*, L1–L4 in the tetralayer (Fig. 1(c)). The calculated local moment is 2.812 $\mu_B$ per Cr, consistent with the experimental value of approximately 2.8 $\mu_B$ [28]. Both bilayer and tetralayer structures are magnetically compensated, allowing a direct comparison of how the layer character governs the electric-field response.

Without an external electric field, the spins in both the bilayer and tetralayer $CrPS_4$ remain degenerate, with their schematic band structures shown in Fig. S1 in SI. When a positive perpendicular electric field is applied to the bilayer $CrPS_4$ (Fig. 2(a)), the energy levels of L1 are raised relative to those of L2, bringing the 1-α VBM and the 2-α CBM closer. At $E = E_{c/bilayer}$, they meet at the Fermi level, while the spin-β gap remains and even become larger (Fig. 3(b)). Reversing the electric field direction, the energy levels reversely shift, *i.e.*, the energy levels of L1 are lowered relative to those of L2. At $E = -E_{c/bilayer}$, the 2-β VBM and the 1-β CBM meet, while the spin-α channel remains gapped (Fig. 2(c)). Thus, the perpendicular electric field induces full spin polarization at the Fermi level, *i.e.*, HM, while the direction of the electric field determines the orientation of that spin polarization.

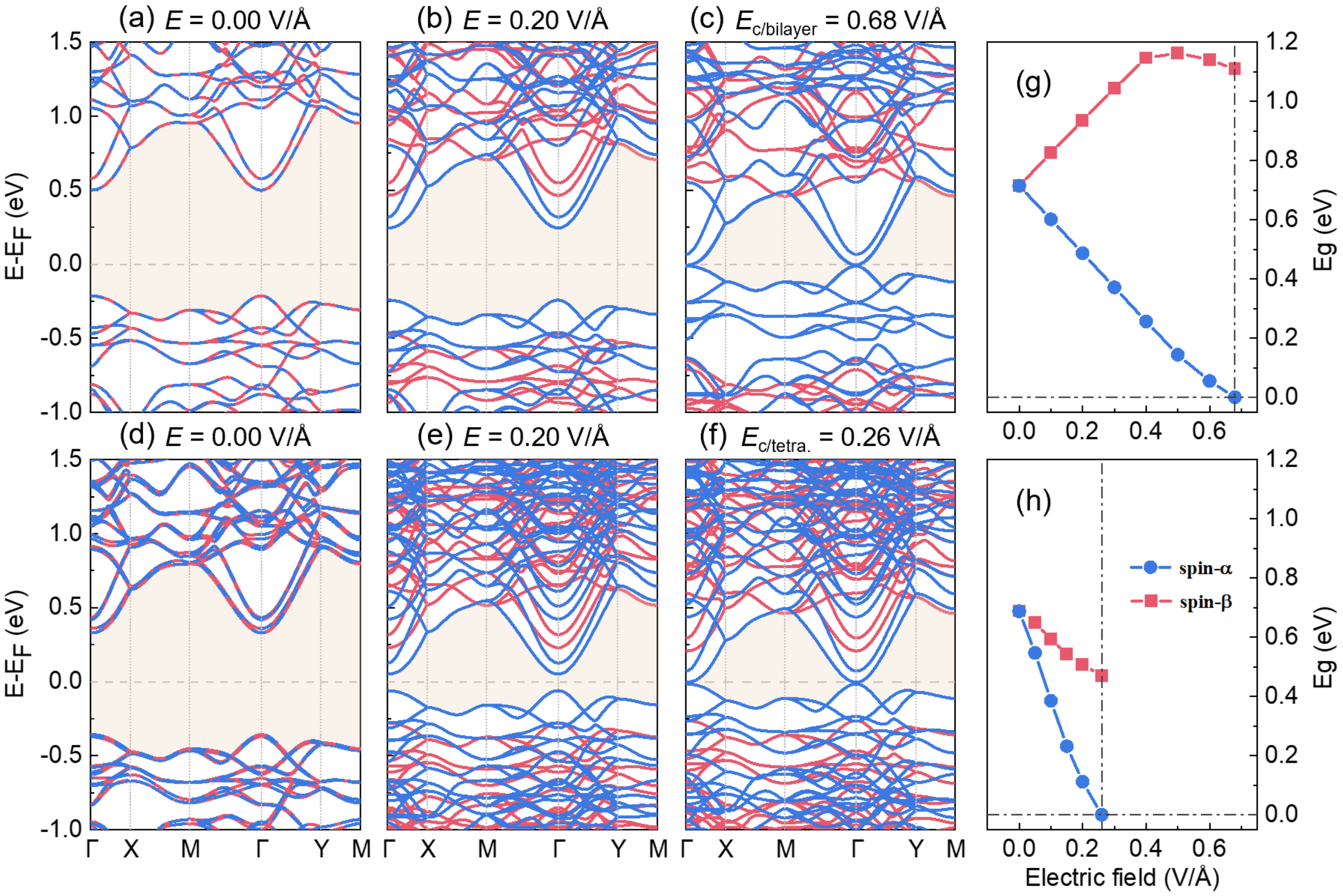

**Fig. 3. Evolution of the spin-resolved band structures and band gaps of the bilayer and tetralayer $CrPS_4$ induced by the electric field.** (a–c) Bilayer bands at $E$ = 0.00, 0.20, and 0.68 V/Å, respectively. (d–f) Tetralayer bands at $E$ = 0.00, 0.20, and 0.26 V/Å, respectively. (g and h) Electric field dependence of the spin-resolved gaps of the bilayer and tetralayer, respectively. Blue and red curves denote spin-α and spin-β, respectively. Vertical dashed lines mark the critical electric fields for the gap closure: $E_{c/bilayer}$ = 0.68 V/Å in (g) and $E_{c/tetra.}$ = 0.26 V/Å in (h).

For the tetralayer $CrPS_4$ (Fig. 2(d)), the positive field points from L4 toward L1 can also create electrostatic potential difference between the layers. Obviously, the largest potential difference accumulates between the outmost layers L1 and L4 (Figs. 2(e, f)). At $E = E_{\text{c/tetra.}}$, the 1-α valence edge and the 4-α conduction edge meet at $E_F$ (Fig. 2(e)). At $E = -E_{\text{c/tetra.}}$, the 4-β valence edge and the 1-β conduction edge meet instead (Fig. 2(f)). We notice that, when 1-α/4-α or1-β/4-β meet at the Fermi level, the bilayer (L1&L2 or L3&L4) in the tetralayer still remains semiconductive (Figs. 2(e, f)), which means that $E_{\text{c/tetra.}}$ must be smaller than $E_{\text{c/bilayer}}$.

Based on the first-principles calculations, we quantitatively compared the spin-resolved band evolution under increasing electric fields in the bilayer and tetralayer $CrPS_4$ (Fig. 3). It is clear that, the electric field has a more pronounced effect on the band gap in the tetralayer $CrPS_4$. When $E$ = 0.0 V/Å, band gaps of the bilayer and tetralayer $CrPS_4$ are 0.71 and 0.69 eV, respectively. When $E$ = 0.20 V/Å, the spin degeneracy in both bilayer and tetralayer $CrPS_4$ is lifted and spin-α gap of the bilayer and tetralayer $CrPS_4$ are 0.49 and 0.11 eV, respectively (Figs. 3(b and e)). Eventually, the spin-α gap in the bilayer $CrPS_4$ closes at $E_{\text{c/bilayer}}$ = 0.68 V/Å and that in the tetralayer $CrPS_4$ closes at $E_{\text{c/tetra.}}$ = 0.26 V/Å (Figs. 3(c and f)). The critical electric field in the tetralayer is significantly reduced, being only about one-third of that in the bilayer. We also present the variation of the spin-β gap with the electric field, which remains semiconducting throughout the electric-field range we considered, ensuring the high purity of the HM within a certain energy window.

To directly see the energy-level shifts of each layer in the tetralayer $CrPS_4$ induced by the electric field, we calculate the spin- and layer-resolved band structures, and show the projected band structures of L1-L4 separately in Figs. 4(a–d), in which $E = E_{\text{c/tetra.}}$ = 0.26 V/Å. It is clear that, from L1 to L4, the energy levels experience a gradual decrease, however, the bandgap of each layer is basically the same. (L1: 0.68 eV, L2: 0.70 eV, L3: 0.69 eV, L4: 0.71 eV). Half metallicity emerges from the overall perspective: both the VBM of L1 and CBM of L4 are spin-α polarized, and they meet at the Fermi level. In addition, we notice that, the gap of spin-β still remains, which are contributed by VBM of L2 and CBM of L3 layer. The results for the opposite electric field are presented in Fig. S2 of the SI. Our first-principles calculations about tetralayer $CrPS_4$ are in complete agreement with the predictions of the theoretical proposal shown in Fig. 2(e).

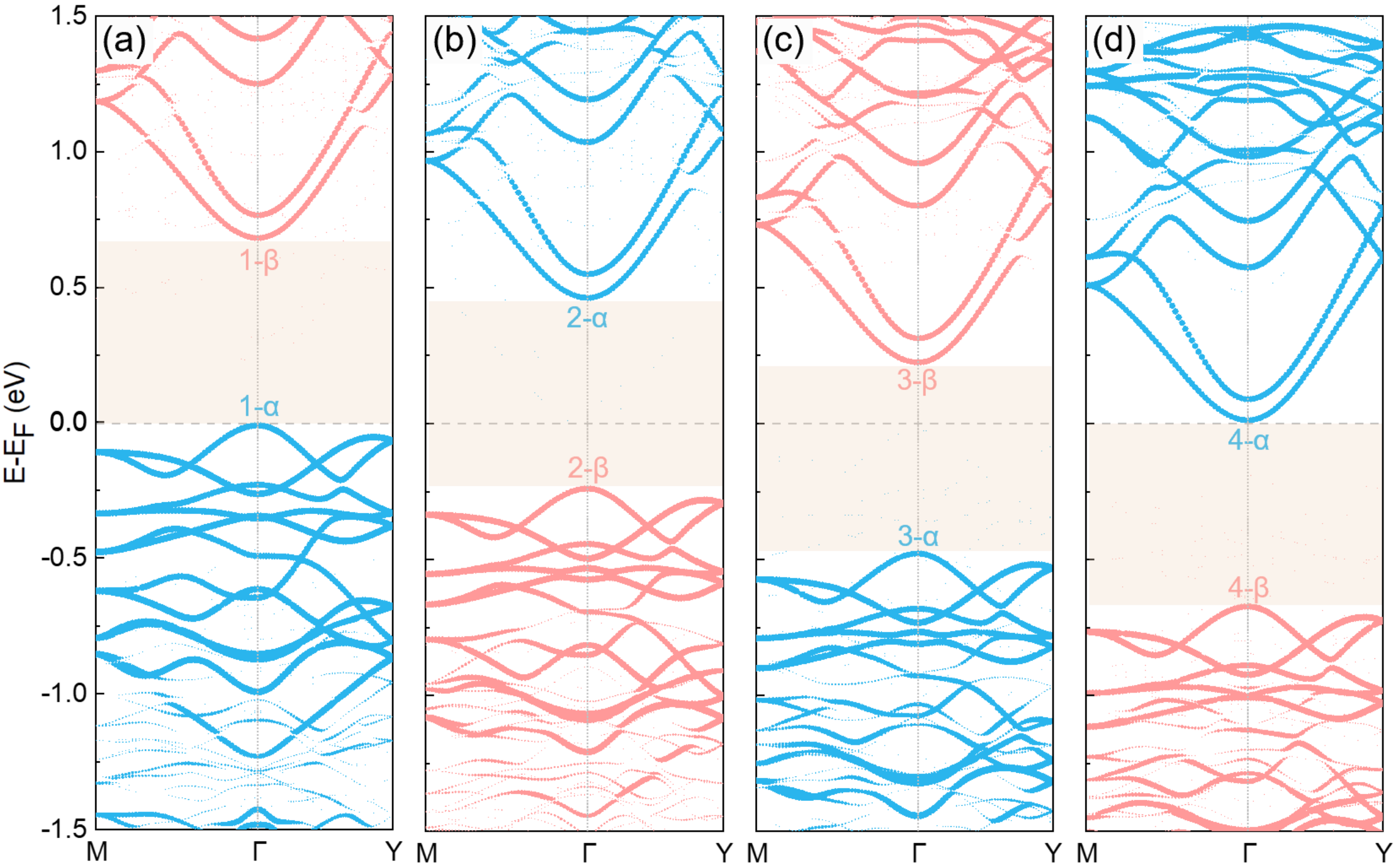

**Fig. 4. Spin-resolved and layer-projected band structures of tetralayer $CrPS_4$ at $E = E_{\text{c/tetra.}}$ = 0.26 V/Å along M–Γ–Y.** (a–d) The projected bands of L1, L2, L3, and L4 layers, in which cyan and pink symbols denote spin-α and spin-β, respectively; symbol size indicates the projection weight on the specified layer. The VBM 1-α (a) and CBM 4-α in (d) meet at the Fermi level $E_F$.

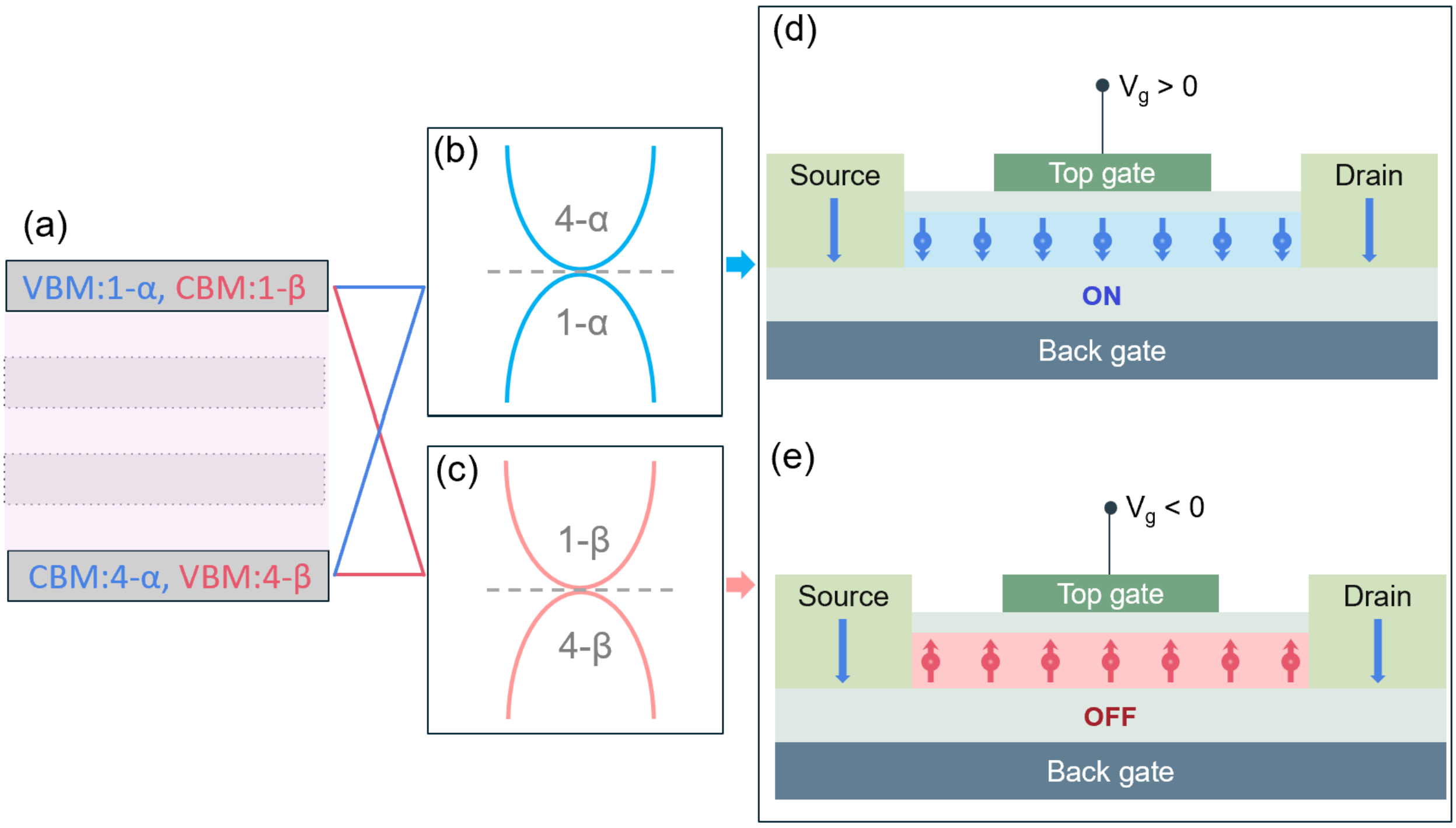

**Fig. 5. Proposed spin field-effect transistor based on the tetralayer A-type AFM $CrPS_4$.** (a) The outermost layers among the tetralayer, as well as the spin components of the CBM and VBM in the outermost layers. (b and c) Two types of HM with spin polarization directions determined by the electric field direction. (d) ON state with $V_g > 0$: the spin-α (↓) channel matches the magnetization of the source and drain contacts. (e) OFF state with $V_g < 0$: the spin-β (↑) channel is mismatched with the magnetization of the contacts. Top and back gates control the perpendicular electric field.

Figure 5 illustrates a proposed device based on tetralayer $CrPS_4$. The outermost layers provide the alternative spin channels α and β (Fig. 5(a)) required for the HM (Figs. 5(b, c)), the electric field direction (*i.e.*, $V_g$) determines which channels occupy the Fermi level (Figs. 5(d, e)), and the matching between the electrode and channel spins determines the ON and OFF state of the device (Figs. 5(d, e)). This kind of spin field-effect transistor (Spin-FET) can serve as a device foundation for future spin logic operations and can also be used for spin memory. Most importantly, compared with the bilayer AFM, the tetralayer reduces the requirement for the electric field and lowers the power consumption. Theoretically, increasing the layer thickness can reduce the demand for the electric field; however, considering device miniaturization and the stability of the magnetic order, tetralayer is a good choice, which we expect future experiments to verify.

In summary, our first-principles calculations provide a comparative demonstration of electric-field-controlled HM in the bilayer and tetralayer A-type AFM $CrPS_4$. The critical field decreases from 0.68 V/Å in the bilayer to 0.26 V/Å in the tetralayer. The larger separation of between the two outmost layers in the tetralayer $CrPS_4$ enhances the electrostatic potential difference and lowers the critical field required for gap closure. Theoretical, this can also be realized by intercalating h-BN into bilayer $CrPS_4$ (Fig. S3 in the SI). From the earliest conceptual proposal [17, 19], to subsequent experimental realization [20], and on to the continued reduction of the electric-field requirement, we are steadily advancing toward low-energy-consumption all-electric-field control.

## Acknowledgments

This work is supported by the National Natural Science Foundation of China with Grant Nos. 62574079, 62274066, 12674056, and 12274117, the Fundamental Research Funds for the Central Universities, and the Program for Innovative Research Team (in Science and Technology) in the University of Henan Province (Grant No. 24IRSTSHN025). Computations were performed at the ECNU Multifunctional Platform for Innovation (001).

# Supporting Information

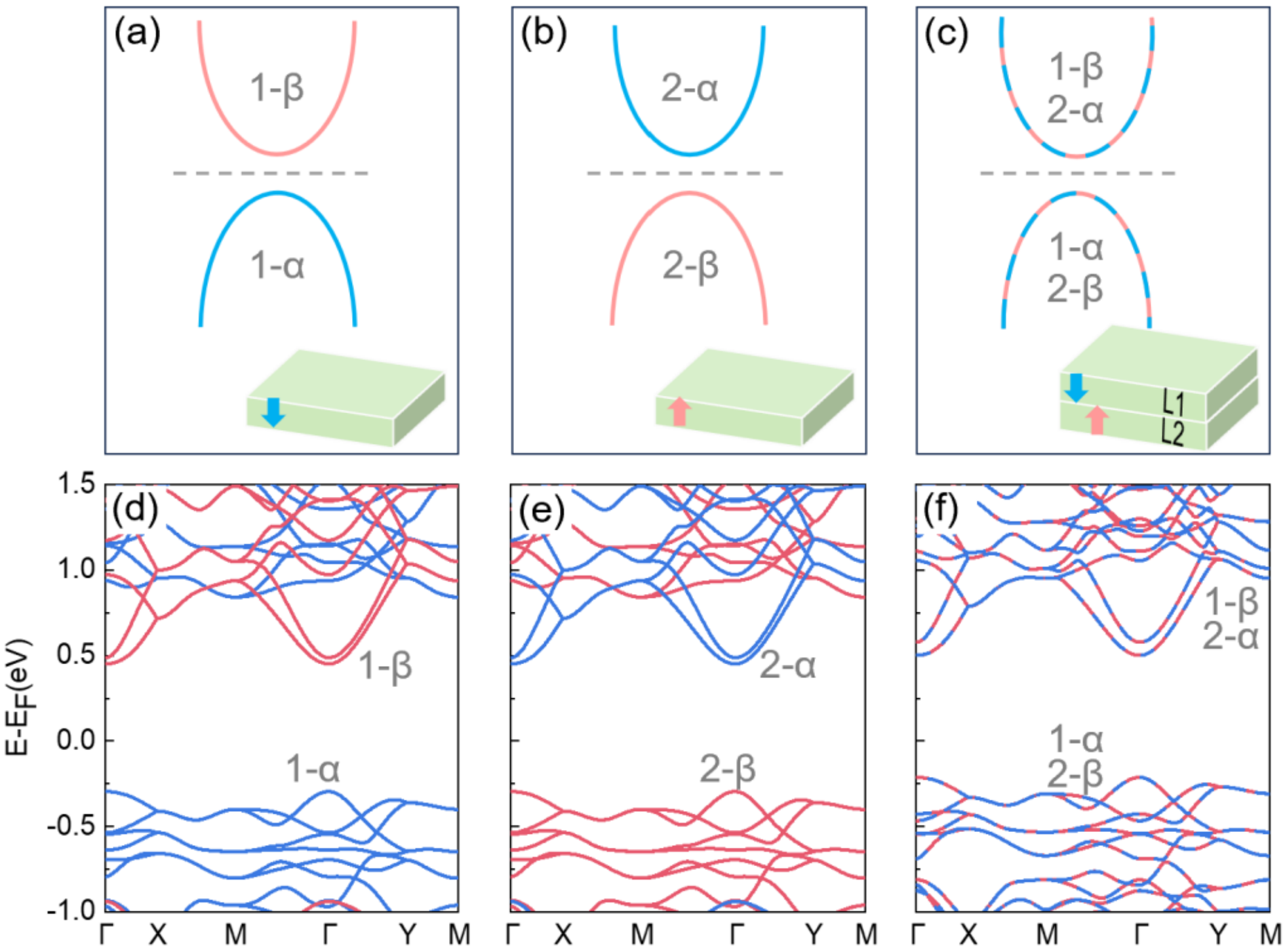

**Fig. S1.** (a–c) Schematic bands of oppositely magnetized monolayers corresponding to L1 and L2, respectively, and the bilayer composed of L1 and L2. (d–f) Calculated spin-resolved band structures of the isolated monolayers corresponding to L1, L2, and the bilayer, respectively. The notation $N$-α(β) denotes the spin-α(β) channel of layer $N$; blue and red denote spin-α and spin-β, respectively.

For the isolated L1 monolayer shown in Fig. S1(a), its CBM is spin-β polarized and VBM is spin-α polarized, which is the characteristic signature of bipolar magnetic semiconductors [1]. For the L2 monolayer in Fig. S1(b), the spin polarization is reversed, compared with the L1 layer. The bilayer AFM is composed of L1 and L2 (Fig. S1(c)), therefore, its energy band is spin-degenerate. Here, N-α(β) denotes the spin-α(β) contribution of layer N. All first-principles calculations for the $CrPS_4$ monolayer and bilayer (Figs. S1(d–f)) are consistent with the schematic band models (Figs. S1(a–c)), which provide the starting point for spin-selective electric-field modulation.

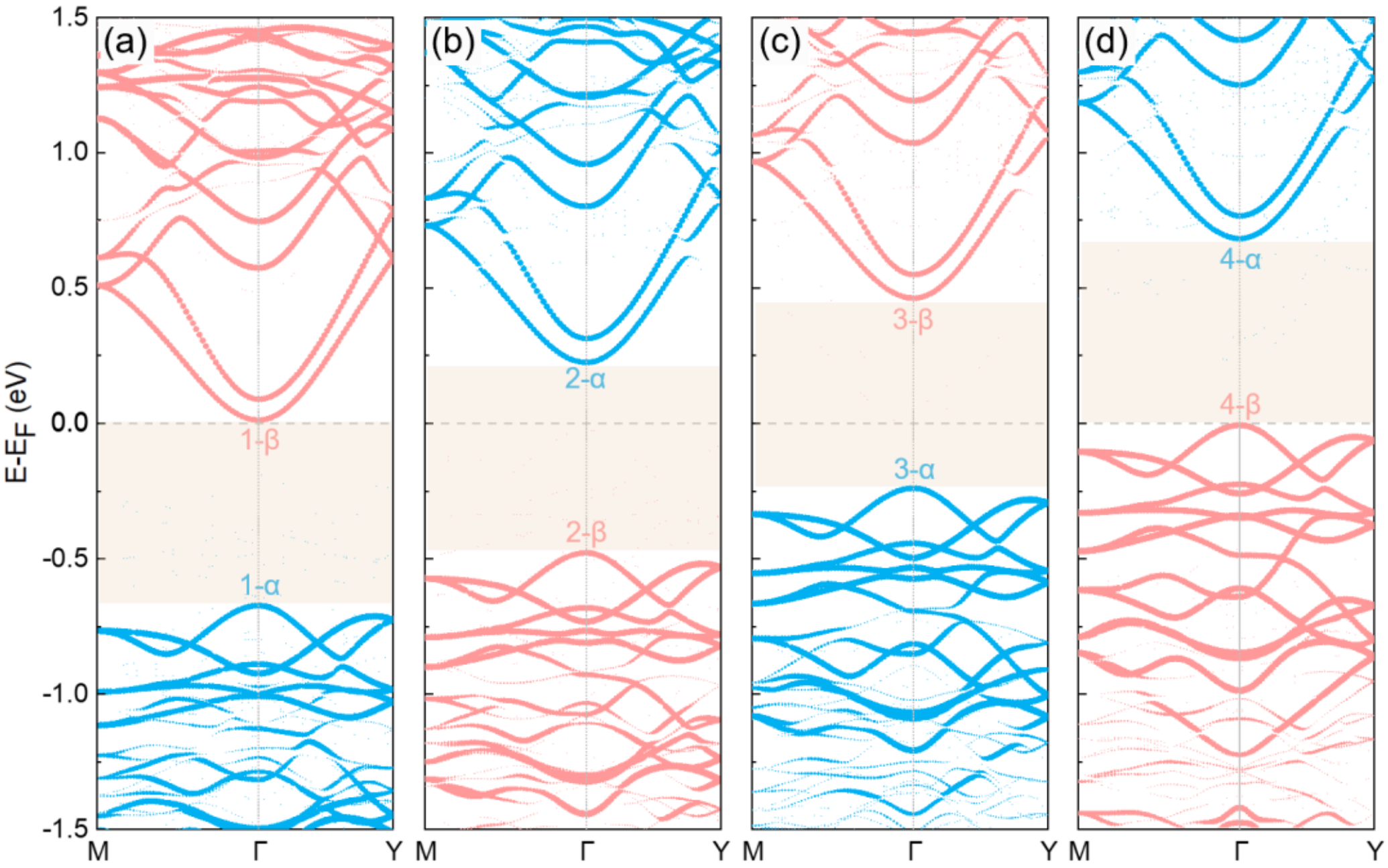

**Fig. S2. Spin-resolved and layer-projected band structures of tetralayer $CrPS_4$ at $E = -E_{c/tetra.}$ = -0.26 V/Å along M–Γ–Y.** (a–d) The projected bands of L1, L2, L3, and L4 layers, in which cyan and pink symbols denote spin-α and spin-β, respectively; symbol size indicates the projection weight on the specified layer. The CBM 1-β (a) and VBM 4-β in (d) meet at the Fermi level $E_F$.

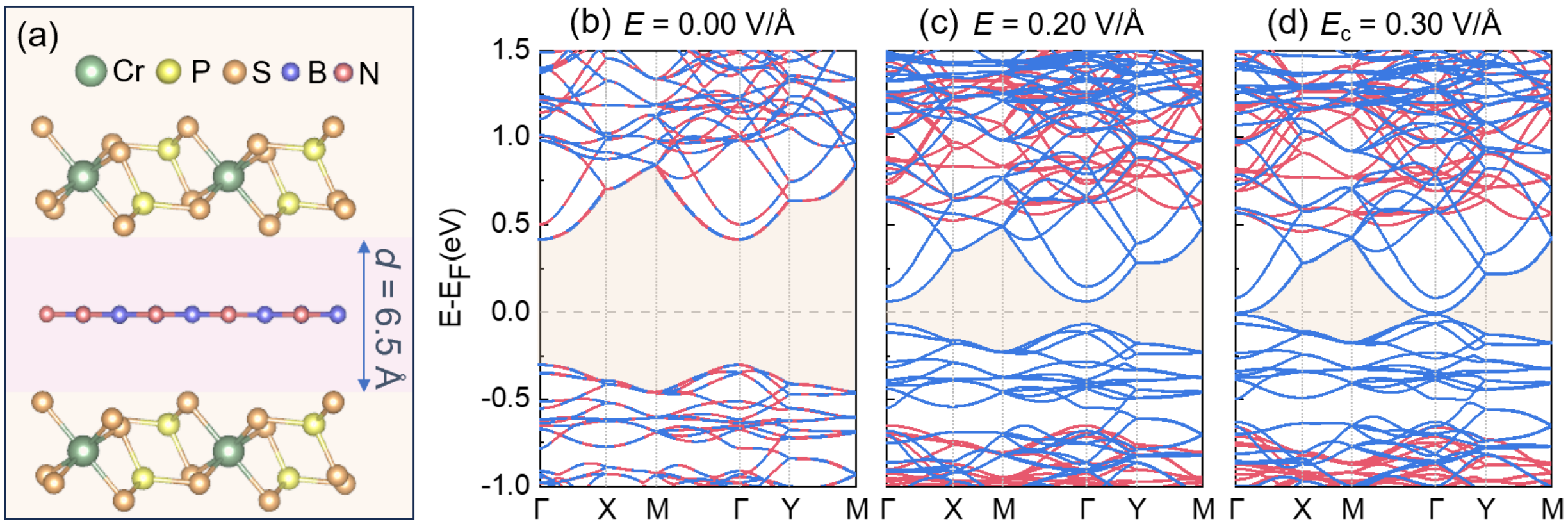

**Fig. S3.** (a) Side view of the $CrPS_4$/h-BN/$CrPS_4$ heterostructures. (b–d) Calculated band structures of $CrPS_4$/h-BN/$CrPS_4$ at $E$ = 0.00, 0.20, and 0.30 V/Å, respectively.